\documentclass[11pt,a4paper]{article}
\usepackage[margin=2.3cm]{geometry}
\usepackage[T1]{fontenc}
\usepackage[utf8]{inputenc}
\usepackage{lmodern}
\usepackage{microtype}
\usepackage{amsmath,amssymb}
\usepackage{booktabs}
\usepackage{multirow}
\usepackage{graphicx}
\usepackage{xcolor}
\usepackage{hyperref}
\usepackage{natbib}
\usepackage{caption}
\usepackage{enumitem}
\usepackage{float}
\setlist{nosep}
\hypersetup{colorlinks=true,linkcolor=black,citecolor=blue!60!black,urlcolor=blue!60!black}
\newcommand{\rhoab}{$\rho_{\mathrm{A+B}}$}
\newcommand{\tg}[1]{\texttt{#1}}

\title{Predicting Perceived Voice Attributes from 8.5~Million Crowd Ratings:\\
Label Reliability, What Limits the Model, and Transfer to Public Speech}
\author{Mikalai Karaliou\\
Vocal Image O\"U, Tallinn, Estonia\\
\texttt{nickk@vocalimage.com}}
\date{December 2026}

\begin{document}
\maketitle

\begin{abstract}
We describe a production model that predicts how listeners perceive a voice --- confident, deep, monotone, nasal, non-native, and so on --- from a short recording. It is trained on 7.2~million tag selections by 425{,}000 users of a voice-training application on 648{,}000 recordings in six languages, two to three orders of magnitude more ratings than prior crowd-rated voice-trait datasets. We report four results. First, split-half rater agreement is not the ceiling for such a model: a head trained on one half of the raters predicts the other half $1.32\times$ better than the first half does, and against the attenuation-corrected ceiling the deployed model reaches 0.85 of the achievable correlation on the twelve most reliable tags. Second, a head on frozen WavLM-Large and Whisper-large-v3 features is sufficient: fine-tuning WavLM, attentive pooling, reliability-aware losses, per-language normalisation, auxiliary speaker attributes and per-rater modelling each change Spearman correlation by a few thousandths or hurt. The one change that helps is self-distillation --- shrinking each recording's crowd shares toward the model's own prediction --- which gives $+0.007$ (95\% CI $[+0.006,+0.008]$). Third, the predictions transfer to public speech: on Common Voice and the Edinburgh International Accents corpus the \tg{non\_native} score separates second-language from native English (AUC 0.89 per clip, 0.82 per speaker) and places Indian, Singaporean and Filipino English with the second-language group; on VoxCeleb2 trait tags are stable within a speaker while situational tags are not, and a tag's stability correlates with the reliability of its labels. Fourth, the distilled model transfers better than the undistilled one on every accent and speech-rate metric, so its gain is not a fit to our raters. The dataset and code are not released.
\end{abstract}

\section{Introduction}

Listeners form fast, consistent impressions of a voice: it sounds confident or weak, warm or harsh, native or accented. These impressions matter for speech training, voice coaching and voice design, but they are not acoustic measurements --- they are population statistics over listeners, and any single listener is a noisy sample of them. Learning to predict such impressions therefore raises two questions that precede any architecture choice: how reliable are the labels, and what is the best a model can do against them?

Vocal Image is a voice-training application in which users record exercises and, separately, rate other users' recordings by selecting any of 18 perceptual tags shown in random order. Over four years this produced 8.5~million tag selections on all recording types; the 7.2~million on voice-exercise recordings are the data of this report (Table~\ref{tab:data}). This report describes the model we trained on those ratings, now serving every new recording in production, and four results that we believe are of interest beyond our product:

\begin{enumerate}[leftmargin=*]
\item \textbf{A rater-split ceiling.} We train a model on the ratings of one random half of the raters and score it against the other half. The model agrees with the held-out half more than the first half does (Spearman 0.509 vs 0.392 on the twelve most reliable tags, $\times1.32$). Split-half agreement is therefore not a ceiling for the model; an attenuation-corrected bound is, and the deployed model reaches 0.85 of it (\S\ref{sec:ceiling}).
\item \textbf{Frozen encoders suffice, and little else helps.} A head on mean/std-pooled, layer-mixed features of frozen WavLM-Large and Whisper-large-v3 reaches $\rho=0.576$ on the main tags. We then tested, with two seeds each on the same features, every change we could think of that targets label noise or domain mismatch: encoder fine-tuning, attentive pooling, a second encoder, reliability-weighted and temperature-scaled losses, per-language feature standardisation, auxiliary gender and age heads, rating-level losses with per-rater embeddings, and a masked-prediction probe of domain shift to decide on continued pretraining. Only self-distillation helps, by $+0.007$ (95\% CI $[+0.006,+0.008]$; \S\ref{sec:limits}). The rest adds a few thousandths at most or hurts, and the probe shows that the pretrained encoder is nearly in-domain for our English recordings.
\item \textbf{The predictions transfer to public speech.} Scored zero-shot on Common Voice, the Edinburgh International Accents corpus and VoxCeleb2 through the production service, the \tg{non\_native} tag separates second-language from native English with AUC 0.89 per clip on Common Voice and 0.82 per speaker on EdAcc, the \tg{fast} and \tg{slow} tags follow measured speech rate ($\rho=0.53/-0.44$), and the trait tags are stable within a speaker across recordings while situational tags are not. Where a tag's labels are unreliable, its predictions tend to be unstable within a speaker too ($\rho=0.48$ between the two over tags; \S\ref{sec:external}).
\item \textbf{The distilled model transfers better.} The self-distilled head beats the undistilled one on every accent and speech-rate metric ($+0.01$--$0.02$ AUC, significant on Common Voice) and is significantly more stable within speaker on 9 of 18 tags and less on 2, so the in-domain gain is not a fit to our raters' idiosyncrasies. It is the deployed model.
\end{enumerate}

Together these point to one conclusion: on perceptual voice attributes at this scale, the labels, not the encoder, bound what can be measured, and the one lever that moved the model was treating it as an additional rater. We also report where the model falls short --- a 0.11--0.13 cross-lingual gap, a non-native tag that within Russian and Spanish barely exceeds chance and that classifies outer-circle Englishes as non-native --- and the production characteristics of the deployed system.

\section{Related work}

Perceived speaker traits have been studied in speech science and in the INTERSPEECH challenge series since the 2012 Speaker Trait Challenge \citep{schuller2012trait}, which posed personality, likability and pathology as classification tasks; the accompanying survey \citep{schuller2015survey} reviews the acoustic correlates and the datasets of that period, typically a few hundred speakers rated by a handful of trained listeners. Crowd-sourced perceptual labels have since been collected at larger scale but still with modest rater pools: pairwise likability of 227 German speakers from 168 listeners \citep{baumann2017ranking}, attractiveness of 1{,}800 Japanese utterances from 885 listeners \citep{suda2024attractive}, and voice similarity of 41.6K utterance pairs from twelve trained raters \citep{ahn2024voxsim}. These studies consistently find moderate inter-rater agreement and systematic listener effects (gender, age), which motivates our treatment of the label as a population share with an explicit reliability analysis. Our data differ in scale --- 7.2M selections from 425K raters --- and in that the raters are the application's own users rather than a recruited panel.

On the modelling side, Vox-Profile \citep{feng2025voxprofile} benchmarks speech foundation models on speaker traits across over fifteen public datasets and reports that WavLM-Large and Whisper-large-v3 lead on most tasks with frozen encoders and a trained head, with unfreezing helping on emotion but not consistently elsewhere. Our ablation and fine-tuning results (\S\ref{sec:ablations}--\ref{sec:finetune}) agree with that picture on a single large in-domain dataset: the Whisper encoder alone carries the perceptual attributes, WavLM adds nothing on top of it, and fine-tuning WavLM adds nothing measurable. The attentive statistics pooling we compare against is that of \citet{okabe2018attentive}; the handcrafted feature set is eGeMAPS \citep{eyben2016gemaps}. Two of the public corpora we evaluate on, Common Voice \citep{ardila2020commonvoice} and the Edinburgh International Accents corpus \citep{sanabria2023edacc}, are among the accent test sets of Vox-Profile.

Learning from subjective crowd labels has mostly been studied in speech emotion recognition, where soft-label training is standard and several works model individual annotators jointly with the consensus \citep{chou2019everyrating,tavernor2024annotators}. We tried the latter on our data (\S\ref{sec:limits}) and found no gain over the binomial soft-label loss, which we attribute to the scale: with 425K raters of a few sessions each, the annotator-specific signal is thin. Our self-distillation is a one-round variant of self-training \citep{hinton2015distill,xie2020noisystudent}, applied as a Bayesian shrinkage of the observed share toward the teacher rather than as a replacement target. Task-adaptive continued pretraining \citep{gururangan2020tapt} has been shown to help wav2vec~2.0 on emotion \citep{chen2022tapt}; rather than run it, we measured the domain shift it would correct with WavLM's own masked-prediction objective \citep{hsu2021hubert} and found it small on English.

\section{Data}
\label{sec:data}

\subsection{Collection}

Users of the application record short exercises (6--60~s; median 18~s after silence trimming). A subset of recordings is placed in a rating feed. Other users listen and select any number of tags from a set of 18, displayed in random order; the median listening time is 12--16~s. One listening by one rater is a \emph{session}; a session selects 1.86 tags on average, 52\% of sessions select exactly one, and 1.1\% select six or more. Table~\ref{tab:data} summarizes the export of 5~November~2026.

\begin{table}[t]
\centering\small
\caption{Dataset volume (voice recordings only).}
\label{tab:data}
\begin{tabular}{lr}
\toprule
Tag selections & 7{,}210{,}736 \\
Rating sessions (valid after filtering, \S\ref{sec:filter}) & 3{,}658{,}049 \\
Raters & 425{,}028 \\
Distinct recordings (after deduplication) & 647{,}732 \\
Recordings with $\geq 5$ valid sessions & 429{,}685 (2{,}331~h) \\
Recordings with $\geq 10$ valid sessions & 38{,}678 \\
Languages (en / ru / es / fr / de / uk) & 75.7 / 11.0 / 10.2 / 1.2 / 1.1 / 0.8 \% \\
\bottomrule
\end{tabular}
\end{table}

\subsection{Tag taxonomy and epochs}

The active tag set is listed in Table~\ref{tab:tags}. The set changed three times over the collection period (October 2024, October 2025, November 2025), giving four epochs: ten tags were retired in November 2025 (\tg{melodic}, \tg{soft}, \tg{hoarse}, \tg{strict}, \tg{thin}, \tg{rough}, \tg{velvety}, \tg{guttural}, \tg{piercing}, \tg{rich}) and eight were added. A tag that was not on screen during a session was neither shown nor selectable, so we record for every tag an \emph{epoch} --- an interval of rating-row identifiers during which it was active --- and treat the tag as unobserved outside it. This is handled by a mask in the loss (\S\ref{sec:loss}) rather than by discarding data; the retired tags are kept as auxiliary training targets. The nine tags introduced in 2025 have about one year of data (610K sessions on 95K recordings) against four years for the eight that have been active since September 2022.

\begin{table}[t]
\centering\small
\caption{Active tags. Tier is a product grouping guided by label reliability (A: split-half $r\gtrsim0.60$, B: $0.50$--$0.60$, C: $<0.50$; \tg{confident} at 0.59 was placed in A by product decision). Split-half $r$ here is the Spearman correlation between the tag shares computed from two random halves of raters, on \emph{all} recordings with $\geq 8$ sessions per half; it is higher than the same statistic on \emph{eval\_core} (Appendix~\ref{app:pertag}), where each half has about five raters. ``Since'' is the first month with ratings for the tag.}
\label{tab:tags}
\begin{tabular}{llcrr}
\toprule
Tag & Tier & Since & Mean share & Split-half $r$ \\
\midrule
\tg{non\_native} & A & 2025-11 & 0.161 & 0.78 \\
\tg{childish}    & A & 2022-09 & 0.058 & 0.75 \\
\tg{deep}        & A & 2022-09 & 0.104 & 0.70 \\
\tg{fast}        & A & 2025-11 & 0.058 & 0.62 \\
\tg{confident}   & A & 2022-09 & 0.172 & 0.59 \\
\tg{weak}        & B & 2022-09 & 0.119 & 0.58 \\
\tg{slow}        & B & 2025-11 & 0.094 & 0.57 \\
\tg{expressive}  & B & 2025-11 & 0.151 & 0.56 \\
\tg{mumbled}     & B & 2025-11 & 0.111 & 0.55 \\
\tg{clear}       & B & 2025-11 & 0.187 & 0.52 \\
\tg{choppy}      & B & 2025-11 & 0.096 & 0.50 \\
\tg{sexy}        & B & 2022-09 & 0.049 & 0.50 \\
\tg{ai\_generated} & C & 2025-10 & 0.028 & 0.49 \\
\tg{monotone}    & C & 2022-09 & 0.168 & 0.48 \\
\tg{harsh}       & C & 2022-09 & 0.038 & 0.40 \\
\tg{warm}        & C & 2024-10 & 0.137 & 0.39 \\
\tg{nasal}       & C & 2022-09 & 0.075 & 0.38 \\
\tg{authentic}   & C & 2025-11 & 0.114 & 0.32 \\
\bottomrule
\end{tabular}
\end{table}

Two properties of the interface shape everything downstream. Because raters select few tags from many, no tag reaches a majority on more than 7\% of recordings; the natural target is the \emph{share} of raters who selected the tag, not a binary label. And because raters see all tags, a tag not selected is a negative within its epoch --- with the caveat that tags compete for the click: if selections were independent at the observed mean shares, about 30\% of sessions would select exactly one tag, whereas 52\% do. The share is therefore ``selected among the shown'', not an independent probability per tag, and we read ``$k$ out of 10 listeners'' in that sense.

\subsection{Rater filtering}
\label{sec:filter}

We drop sessions with more than six tags (0.44\%) and sessions with a recorded listening time under 3~s (0.50\%). Rater quality is estimated from agreement with other raters on recordings with at least eight other sessions: for each shown tag, $\mathrm{agree}_{t}=1-|x_{rt}-p^{-r}_{at}|$, where $x_{rt}$ is the rater's choice and $p^{-r}_{at}$ the share among the other raters, minus the agreement a random rater with the same click rate would obtain. The score is shrunk toward the population prior with $k=20$ pseudo-sessions, $s'_r=(n_r s_r + k\,\bar s)/(n_r+k)$, and mapped to a weight $w_r=\mathrm{clip}(s'_r/s'_{p90},0,1)$. Raters with $w_r<0.2$ and at least 20 sessions are excluded (4,385 raters, 4.9\% of sessions); below 20 sessions a rater is only down-weighted, and raters with fewer than five sessions receive the prior weight 0.7. Without shrinkage the same threshold excluded 19.8\% of sessions, almost all of them raters with 5--9 sessions whose low score was noise. Within a recording with $\geq20$ sessions, no single rater contributes more than 5\% of the weight, which bounds the influence of 125 raters with over 1{,}000 sessions each. The per-tag target is then $p_t=\mathrm{sel}_t/\mathrm{shown}_t$ with rater-weighted counts.

\subsection{Splits}

Recordings are split by author ($85/5/10$ by hash), so no speaker appears in two splits; exact-duplicate files are grouped and kept in one split. All evaluation below is on \emph{eval\_core}: the 3{,}473 test recordings with at least ten valid sessions that pass a quality filter (not silent, $\geq3$~s after trimming, SNR $\geq5$~dB).

\section{Label reliability and the ceiling}
\label{sec:ceiling}

The conventional ceiling for a crowd-labelled task is split-half reliability: the correlation $r$ between shares computed from two disjoint halves of the raters. Spearman--Brown extrapolation, $r_{SB}=2r/(1+r)$, estimates the reliability of the full share, and the attenuation bound for a predictor scored against the full share is $C=\sqrt{r_{SB}}$. Table~\ref{tab:tags} gives $r$ on all recordings with at least eight sessions per half; Table~\ref{tab:matched} gives $r$ and $C$ on \emph{eval\_core}, which is what the per-tag $\rho/C$ below uses. The two differ because \emph{eval\_core} halves have about five raters each: the Spearman--Brown formula is derived for Pearson correlation of continuous scores, and on discrete shares from few raters it is only approximate.

Neither the split-half $r$ nor its Spearman--Brown extrapolation is the right ceiling for a model, and the rater-split experiment shows why. We trained the production head (\S\ref{sec:model}) on targets computed from one random half of the raters only (hashed by rater, 50.6\%/49.4\% of sessions), and scored it on \emph{eval\_core} against targets from the other half (Table~\ref{tab:ceiling}). On the twelve tier-A/B tags the half-A raters correlate with the half-B raters at 0.392; the model trained on half A correlates with half B at 0.509, a factor of 1.32. The ratio exceeds 1 on 17 of 18 tags; the exception is \tg{ai\_generated} (0.89): raters agree with each other on it about as well as on the other tier-C tags, but the model does not find what they agree on (mean share 2.8\%).

\begin{table}[t]
\centering\small
\caption{Rater-split ceiling on \emph{eval\_core}. $\rho_{\mathrm{human}}$: Spearman between the two rater halves. $\rho_{\mathrm{model}}$: Spearman between a head trained on half-A targets and the half-B targets (mean of two seeds). Ceiling $=\sqrt{\rho_{\mathrm{human}}}$.}
\label{tab:ceiling}
\begin{tabular}{lcccccc}
\toprule
Tier & $n_{\mathrm{tags}}$ & $\rho_{\mathrm{human}}$ & $\rho_{\mathrm{model}}$ & ratio & ceiling & model / ceiling \\
\midrule
A    & 5  & 0.447 & 0.541 & 1.22 & 0.665 & 0.81 \\
B    & 7  & 0.353 & 0.486 & 1.39 & 0.592 & 0.82 \\
A+B  & 12 & 0.392 & 0.509 & 1.32 & 0.622 & 0.81 \\
C    & 6  & 0.238 & 0.323 & 1.37 & 0.487 & 0.66 \\
All  & 18 & 0.341 & 0.447 & 1.34 & 0.577 & 0.76 \\
\bottomrule
\end{tabular}
\end{table}

The interpretation is simple. A recording has on average ten sessions, so each half-share is an estimate from five raters. The model has seen hundreds of thousands of recordings and effectively pools over far more raters than any one recording has; its prediction is a less noisy estimate of the population share than a five-rater sample. The right bound is the attenuation ceiling $C=\sqrt{\rho_{\mathrm{human}}}$, the correlation a perfect predictor of the population share would achieve against a half-sample. Against it, the half-rater model reaches 0.81 on tiers A and B. An equivalent statement is in raters: by Spearman--Brown, the number of raters whose pooled share would correlate with the held-out half as well as this half-rater model does is about 17 on average over tiers A and B (median 18; from about 8 for \tg{fast} and 9 for \tg{childish} to 28 for \tg{confident} and 32 for \tg{monotone}; Table~\ref{tab:ceilingtags}), against the five a half-sample has. The same arithmetic applied to the deployed model against the full-panel share gives about 26 (median 25), but the formula is stretched there and we do not lean on it.\footnote{With $r=\rho_{\mathrm{human}}$ the reliability of a five-rater share, a $k$-rater share has reliability $r_k=\tfrac{k}{5}r/(1+(\tfrac{k}{5}-1)r)$, and the model's implied reliability is $\rho_{\mathrm{model}}^2/r$; $k$ solves $r_k=\rho_{\mathrm{model}}^2/r$. It assumes ten sessions per recording and the Spearman--Brown form, so it is indicative.} We use $\rho/C$ per tag as the primary quality metric below, with $C=\sqrt{2r/(1+r)}$ from a rater split on the evaluation records themselves. For this ratio to be meaningful, $\rho$, $r$ and $C$ must be computed on the same records --- those on which the tag was shown in both rater halves (3{,}465 of the 3{,}473 for the 2022 tags, 1{,}667--2{,}562 for the later ones). On these matched sets the full model against the full target reaches $\rho/C=0.836$ (v1.0) and $0.849$ (v1.1) on tiers A and B, and $0.797$ / $0.810$ over all 18 tags (Table~\ref{tab:main}, Appendix~\ref{app:pertag}). Computing $\rho$ on every record where the tag was shown but $r$ only on the matched records gives 0.77 instead; the matched records have more sessions and less noisy targets, and mixing the two sets understates the model. Because the attenuation formula is derived for Pearson correlation, we also computed the ratio with Pearson throughout: 0.919 on tiers A and B and 0.888 over all tags for v1.1, so the Spearman figure is the conservative one. The absolute level is therefore known to within this range, 0.85--0.92; the comparisons between models below do not depend on it.

\begin{figure}[t]
\centering
\includegraphics[width=0.9\linewidth]{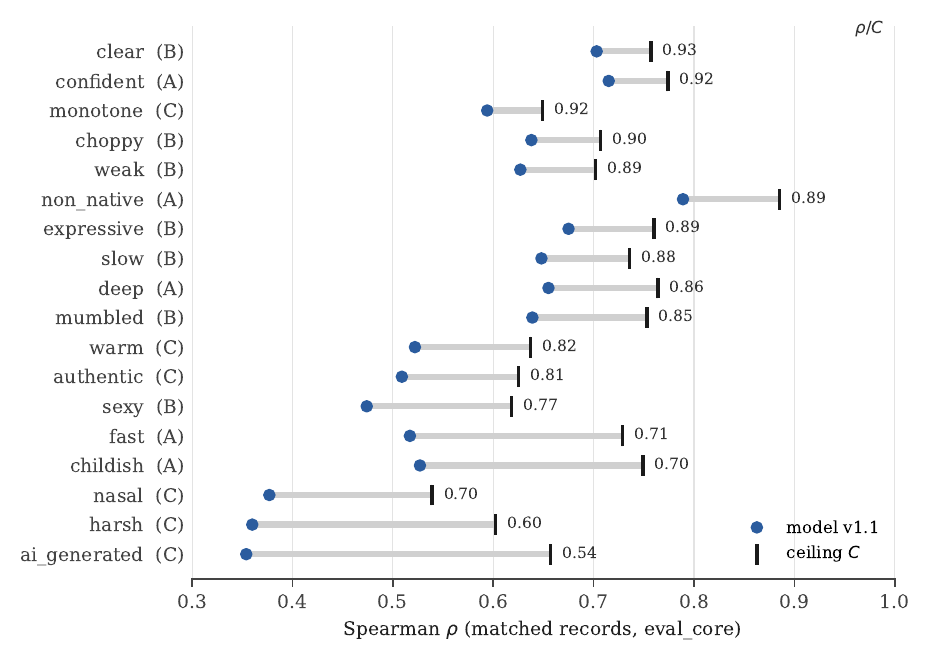}
\caption{Per-tag Spearman $\rho$ of the deployed head (v1.1) against the attenuation ceiling $C$ on the matched \emph{eval\_core} records (Table~\ref{tab:matched}), sorted by $\rho/C$. The grey bar is the distance to the ceiling.}
\label{fig:ceiling}
\end{figure}

\section{Model}
\label{sec:model}

\subsection{Features}

Each recording is resampled to 16~kHz, mono, peak-normalized, and silence-trimmed at the edges; training uses the first 30~s. Two frozen encoders are run once per recording:
\begin{itemize}[leftmargin=*]
\item \textbf{WavLM-Large} \citep{chen2022wavlm} (316M parameters, 24 layers, 1024-d): mean and standard deviation over time of each of the 25 hidden-state levels.
\item \textbf{Whisper-large-v3 encoder} \citep{radford2023whisper} (635M, 32 layers, 1280-d; 30~s log-mel window, 128 bins): the same statistics over the 33 levels, masked to the recording's actual length.
\end{itemize}
Per encoder, the 25 (or 33) level statistics are standardized with fixed training statistics and combined with a learned softmax-weighted mix over levels, giving 2048 and 2560 dimensions respectively. To these we concatenate 95 handcrafted features --- eGeMAPS~v02 \citep{eyben2016gemaps} functionals (88) plus syllable rate and pause statistics --- projected to 128 dimensions, and a 16-dimensional embedding of the recording's language (one of en, ru, es, fr, de, uk, other). The language is an input because \tg{non\_native} is meaningless without it.

\subsection{Head and loss}
\label{sec:loss}

The head is $\mathrm{Dropout}(0.2)\to\mathrm{Linear}(4752\to1024)\to\mathrm{GELU}\to\mathrm{LayerNorm}\to\mathrm{Dropout}(0.2)\to\mathrm{Linear}(1024\to28)$, with 18 outputs for the active tags and 10 for the retired auxiliary tags. The output $\sigma(z_t)$ is the predicted share of raters who would select tag $t$.

Treating each rater's choice of a tag as a binary draw, we model $\mathrm{sel}_t\sim\mathrm{Binomial}(\mathrm{shown}_t,\sigma(z_t))$ and minimize a binary cross-entropy against the soft target $p_t$, weighted by a damped count (the binomial log-likelihood would weight by $\mathrm{shown}_t$; we use $\mathrm{shown}_t^{1/2}$, which was better on validation):
\begin{equation}
\mathcal{L}=\frac{\sum_{a,t} m_{at}\,c_{at}\,w_t\,\big[-p_{at}\log\sigma(z_{at})-(1-p_{at})\log(1-\sigma(z_{at}))\big]}{\sum_{a,t} m_{at}\,w_t},
\end{equation}
where $m_{at}=\mathbf{1}[\mathrm{shown}_{at}>0]$ is the epoch mask, $c_{at}=\mathrm{shown}_{at}^{1/2}$, normalized to unit mean over the unmasked pairs of the batch, weights recordings by the square root of their number of ratings, and $w_t=1$ for active tags and $0.5$ for auxiliary tags. The mask is what lets the four tag epochs coexist in one model: a tag that was not on screen contributes neither loss nor gradient.

Training: AdamW, learning rate $10^{-3}$, weight decay 0.01, batch 512, at most 20 epochs with early stopping on validation NLL (patience 3). Recordings with fewer than three valid sessions are excluded from training; 457K remain. Each run takes about 40 minutes on one L40S once features are extracted; feature extraction takes 2.6~h (WavLM) and 5.9~h (Whisper) for 536K recordings. Per-tag isotonic calibration is fitted on validation recordings with $\geq5$ sessions. The production model is the seed with the lower validation NLL of two.

\section{Results}
\label{sec:results}

\begin{table}[t]
\centering\small
\caption{Main results on \emph{eval\_core} (3{,}473 test recordings with $\geq10$ sessions). $\rho$: Spearman between predicted and observed share, mean over tags. AUC at threshold $p_t\geq0.3$. NLL ratio: binomial NLL relative to the constant predictor. ECE after calibration. $\rho/C$: fraction of the attenuation ceiling, with $\rho$, $r$ and $C$ on the matched record sets of \S\ref{sec:ceiling} (the $\rho$ column is on all records where the tag was shown, hence not simply $\rho/C\times C$); for the baselines it is from a refit on the same records. The first block is the frozen head trained on crowd shares (v1.0, one seed, on the original feature cache); the second is the same head after self-distillation (\S\ref{sec:distill}; v1.1, two-seed means on the re-extracted cache), which is the deployed model. The like-for-like comparison is in Table~\ref{tab:m5}, where the undistilled reference on the same cache is $0.5756$. Baselines: train-mean constant; per-tag logistic regression on eGeMAPS + language; last-layer mean pooling of frozen WavLM-Base+ with a linear head.}
\label{tab:main}
\begin{tabular}{llccccc}
\toprule
Model & Tier & $\rho$ & AUC@0.3 & NLL ratio & ECE & $\rho/C$ \\
\midrule
\multirow{4}{*}{Frozen WavLM-L + Whisper-L enc. (v1.0)}
 & A   & 0.595 & 0.918 & 0.812 & 0.013 & 0.809 \\
 & B   & 0.558 & 0.859 & 0.884 & 0.012 & 0.855 \\
 & A+B & 0.573 & 0.884 & 0.854 & 0.012 & 0.836 \\
 & C   & 0.424 & 0.807 & 0.941 & 0.008 & 0.718 \\
\midrule
\multirow{4}{*}{\quad + self-distillation, $\lambda=8$ (v1.1, deployed)}
 & A   & 0.602 & 0.921 & 0.809 & 0.012 & 0.817 \\
 & B   & 0.569 & 0.867 & 0.880 & 0.010 & 0.873 \\
 & A+B & \textbf{0.582} & \textbf{0.889} & \textbf{0.850} & \textbf{0.011} & \textbf{0.849} \\
 & C   & 0.431 & 0.811 & 0.934 & 0.007 & 0.731 \\
\midrule
WavLM-Base+ frozen, linear & A+B & 0.496 & 0.839 & 0.891 & 0.021 & 0.716 \\
eGeMAPS + logistic regression & A+B & 0.395 & 0.774 & 0.932 & 0.015 & 0.568 \\
Constant & A+B & --- & 0.500 & 1.000 & 0.020 & --- \\
\bottomrule
\end{tabular}
\end{table}

Table~\ref{tab:main} gives the main results; the per-tag breakdown is in Appendix~\ref{app:pertag} and Figure~\ref{fig:ceiling}. The sections that follow (\S\ref{sec:ablations}--\ref{sec:finetune}) analyse the frozen head trained directly on the crowd shares, v1.0; \S\ref{sec:limits} then reports the experiments that led to the deployed v1.1, which differs only in its training targets. On the twelve tier-A/B tags the frozen head reaches $\rho=0.573$, AUC 0.884, and 84\% of the attenuation ceiling; it reduces binomial NLL by 15\% over the constant predictor where the stronger baseline reduces it by 11\%. Re-extracting all features six weeks later and retraining with two seeds reproduced it at $0.576\pm0.002$. The deployed v1.1 improves every column: $\rho=0.582$, AUC 0.889, 85\% of the ceiling, and a lower ECE; the paired bootstrap difference between the two bundles is $+0.0095$ on \rhoab{} (95\% CI $[+0.0078,+0.0113]$) and $+0.0089$ over all tags. Against unweighted test targets (every rater weight 1) both numbers are $0.006$ lower and the difference is unchanged. Calibration error after isotonic regression is 0.012, so the predicted shares can be shown to users directly as ``$k$ out of 10 listeners''. On the matched sets (Table~\ref{tab:matched}) ten of the twelve tier-A/B tags exceed $0.75\,C$ for v1.1 (\tg{clear} 0.93, \tg{confident} 0.92, \tg{choppy} 0.90, \tg{weak} 0.89, \tg{non\_native} 0.89, \tg{expressive} 0.89, \tg{slow} 0.88, \tg{deep} 0.86, \tg{mumbled} 0.85, \tg{sexy} 0.77); the two furthest from their ceiling are \tg{childish} (0.70) and \tg{fast} (0.71). \tg{fast} correlates only 0.20 with our syllable-rate feature, which suggests the handcrafted tempo estimate is weak rather than that tempo is hard to hear; on Common Voice, where a transcript gives the true rate, the tag follows it at $\rho=0.53$ (\S\ref{sec:external}).

\paragraph{Tier C.} The six low-reliability tags reach 72--73\% of their (low) ceilings. \tg{monotone} is the striking case: on \emph{eval\_core} the two rater halves agree at only $r=0.27$ ($0.48$ on the full data), yet the model reaches $\rho=0.594$, 0.92 of the ceiling --- the model is far more consistent than the raters. \tg{ai\_generated} is the opposite: the model is below the human half (ratio 0.89) and $\rho/C=0.52$ (v1.0; 0.54 for v1.1), although raters agree on it no less than on the other tier-C tags; whatever they hear, the features do not carry it, and we do not expose the tag to users.

\paragraph{Languages.} Table~\ref{tab:lang} shows the within-language results. The gap between English and the better of Russian or Spanish is 0.108 (mean over 18 tags), and 0.130 against the worse; both are above our 0.08 target, and neither moves in any experiment of \S\ref{sec:limits} (0.125--0.134). Part of it is the labels: within-language split-half reliability is lower outside English ($r=0.35$ en, $0.30$ ru, $0.27$ es over 18 tags), and so is the ceiling ($C=0.71/0.67/0.63$). Relative to the within-language ceiling the model reaches $0.82$ in English, $0.73$ in Russian and $0.70$ in Spanish (v1.1), so about 40\% of the raw gap is label reliability and the rest is the model. Two tags account for much of the remainder: \tg{non\_native}, at $\rho/C=0.28$ and $0.19$ in Russian and Spanish (next paragraph), and \tg{fast} in Spanish, where the raters themselves barely agree ($r=0.06$). English is 76\% of the data; per-language groups within \emph{eval\_core} are small (476 Spanish recordings), so the ru/es numbers carry wide intervals.

\begin{table}[t]
\centering\small
\caption{Results by language of the recording on \emph{eval\_core}. Mean over 18 tags. English is 48\% of \emph{eval\_core} against 76\% of all recordings, an effect of the $\geq10$-session filter that we have not investigated; the remaining 546 records are French, German, Ukrainian and recordings whose language field is missing, none of which has 100 records with the 2025 tags, and are omitted.}
\label{tab:lang}
\begin{tabular}{lrccc}
\toprule
Language & $n$ & $\rho$ & AUC@0.3 & ECE \\
\midrule
en & 1{,}660 & 0.544 & 0.868 & 0.012 \\
ru & 791   & 0.436 & 0.847 & 0.015 \\
es & 476   & 0.414 & 0.836 & 0.018 \\
\bottomrule
\end{tabular}
\end{table}

\paragraph{Non-native accent.} \tg{non\_native} is the most reliable tag ($r=0.78$) and the model reaches $\rho=0.662$ overall. But since language is an input, the question is what the model adds \emph{within} a language. Within English it reaches 0.730; within French and German 0.49--0.51; within Russian 0.181 and within Spanish 0.059. Outside English the model has mostly learned the per-language mean of the tag, not within-language accent. The reason is in the data: recordings are rated largely by users of the same app language, the mean \tg{non\_native} share is 0.185 in English (whose speakers include many second-language users of the app) against 0.085--0.106 in Spanish and Russian, and within those two languages there is little variance to learn from --- 76\% of all recordings are English. In production the tag is shown only for English recordings.

\section{Ablations}
\label{sec:ablations}

\begin{table}[t]
\centering\small
\caption{Ablations on \emph{eval\_core}. Rows above the rule are two-seed means; the first three on the full 457K training set, the pooling comparison and the 50K row on the 50K subset named in them. Rows below are from an earlier WavLM-only grid (no Whisper branch, 202K training recordings, one seed) and are reported for completeness; differences under 0.005 are within run-to-run noise.}
\label{tab:ablations}
\footnotesize
\begin{tabular}{lcccc}
\toprule
Configuration & \rhoab{} & $\rho_{\mathrm{all}}$ & $\Delta$\rhoab{} & $\Delta\rho_{\mathrm{all}}$ \\
\midrule
WavLM-L + Whisper-L enc. + handcrafted + aux + rater weights (full) & 0.575 & 0.525 & --- & --- \\
\quad $-$ Whisper (WavLM only) & 0.568 & 0.515 & $-0.007$ & $-0.010$ \\
\quad $-$ WavLM (Whisper only) & 0.575 & 0.526 & $0.000$ & $+0.001$ \\
\quad $+$ per-language centering of \tg{non\_native} target & 0.568 & 0.520 & $-0.007$ & $-0.005$ \\
\quad training set 50K ($n_{\mathrm{sessions}}\geq9$) instead of 457K & 0.570 & 0.514 & $-0.005$ & $-0.011$ \\
\quad attentive statistics pooling over frames (50K) & 0.563 & 0.510 & $-0.012$ & $-0.015$ \\
\midrule
WavLM-only grid, 202K, 1 seed (reference) & 0.553 & 0.504 & --- & --- \\
\quad $-$ handcrafted & 0.552 & 0.503 & $-0.001$ & $-0.001$ \\
\quad $-$ auxiliary tags & 0.553 & 0.503 & $0.000$ & $-0.001$ \\
\quad $-$ rater weights & 0.551 & 0.501 & $-0.002$ & $-0.003$ \\
\quad all three off & 0.548 & 0.498 & $-0.005$ & $-0.006$ \\
\bottomrule
\end{tabular}
\end{table}

Table~\ref{tab:ablations} removes one component at a time. Three findings:

\textbf{The Whisper encoder alone suffices.} Dropping WavLM-Large and keeping only the Whisper encoder changes \rhoab{} by $0.000$; dropping Whisper costs $0.007$ --- as much as the whole gain of self-distillation (\S\ref{sec:distill}), so the two encoders are not symmetric: Whisper carries everything WavLM does and a little more. (In production WavLM could be removed without loss; we keep it because the ONNX graph was built around both.) Per tag, adding Whisper to WavLM gains between $+0.003$ and $+0.020$, with the largest gains on \tg{warm}, \tg{authentic} and \tg{monotone}, with \tg{warm} at $+0.0196$ the largest; none reaches our pre-set threshold of $0.020$ for unfreezing the Whisper branch, which therefore stays frozen. The one place the Whisper branch is clearly useful is \tg{non\_native} within Russian: a paired bootstrap (2{,}000 resamples) of the within-language $\rho$ gives $+0.053$ (95\% CI $[+0.013,+0.099]$) on all test records; within Spanish the estimate is $+0.024$ with an interval covering zero.

\textbf{Simpler pooling wins.} Attentive statistics pooling \citep{okabe2018attentive} over 50~Hz frames, with the same fixed layer mix, is $0.007$ (A+B) and $0.004$ (all tags) below mean/std pooling of the same frames on the same 50K training set. On this subset attentive pooling finds nothing that the per-level mean/std statistics miss.

\textbf{The small switches are small.} Handcrafted features, auxiliary tags and rater weights each contribute $\leq0.003$ individually and $0.005$ jointly on the WavLM-only grid. We keep all three: the handcrafted features provide interpretable quantities (tempo, pitch) for the product, and rater weighting is cheap. Centering the \tg{non\_native} target per language does not help within-language prediction and removes between-language signal (overall $\rho$ 0.668 $\to$ 0.587); it is off.

\section{Does fine-tuning help?}
\label{sec:finetune}

We ran two fine-tuning experiments on WavLM-Large (CNN front-end frozen, layer-wise learning-rate decay, EMA 0.999, bf16, gradient checkpointing on one L40S), with the Whisper branch frozen and taken from the feature cache.

\textbf{Run 1} used 337K recordings ($n_{\mathrm{sessions}}\geq5$), two epochs, LLRD 0.85, head learning rate $10^{-4}$, and light augmentation (gain, MP3 re-encoding, random crop). After the first half-epoch it was $0.010$ below the frozen head on validation; it recovered to the frozen level by epoch 1.0 and finished at $+0.003$ above the frozen WavLM-only head and $-0.002$ below the frozen WavLM+Whisper head. On \emph{eval\_core}: $\rho_{\mathrm{A+B}}=0.572$ against $0.575$ frozen. Wall time 34~h.

\textbf{Run 2} addressed the obvious objections: cleaner labels (50K recordings with $\geq9$ sessions), stronger augmentation (MUSAN noise and music, simulated room impulse responses, gain, MP3, crop, each at $p=0.5$; 96\% of recordings get at least one), a less conservative schedule (LLRD 0.9, head learning rate $3\times10^{-4}$), and three epochs. Validation $\rho$ rose monotonically and plateaued at 0.381 --- exactly the frozen head on the same validation set (0.379 and 0.381 for the two seeds). On \emph{eval\_core}: $\rho_{\mathrm{A+B}}=0.575$ against $0.570$ for the frozen head on the same 50K, $+0.004$ before rounding. Per tag it leads on 13 of 18 (up to $+0.025$ on \tg{warm}, \tg{expressive}, \tg{sexy}, \tg{authentic}) and trails on \tg{mumbled} ($-0.014$) and \tg{nasal}. Wall time 8~h.

We set $+0.01$ as the bar for adopting a fine-tuned model into production and neither run cleared it; the frozen head stayed in production. We read this together with the ceiling analysis. The labels bound what can be measured: the attenuation ceiling on the main tags is $C\approx0.75$, and the model is at 0.85 of it by Spearman and 0.92 by Pearson. What explains the remaining 8--15\% we do not know. It is not training-set size --- a nine-fold increase in training recordings (50K $\to$ 457K, Table~\ref{tab:ablations}) buys only $+0.005$, so the head has converged --- and \S\ref{sec:limits} tests which kinds of change move it. Both fine-tuning runs were on WavLM-Large; the Whisper encoder, which turns out to be the one that matters (\S\ref{sec:ablations}), was not fine-tuned, and the conclusion is correspondingly limited. Pitch shift, speed perturbation and time stretch were excluded from augmentation throughout, since they change the perceived attribute.

\section{What limits the model?}
\label{sec:limits}

If the labels are the bottleneck, then changes that address label noise, rather than the encoder, should be the ones that help. We tested this with a second round of experiments, all on one re-extracted feature cache, each with two seeds, against a two-seed reference of the frozen head (\rhoab{} $=0.5756$, seed sd $0.0023$). Table~\ref{tab:m5} lists every variant; the rest of this section explains them.

\begin{table}[t]
\centering\small
\caption{Second-round experiments on \emph{eval\_core}, two-seed means on one feature cache. sd is over seeds; $\Delta$ is against the reference row. ``Ensemble'' rows average the logits of the two seeds and have no sd. $\lambda$: teacher pseudo-count; $m$: minimum valid sessions for a training recording. Paired-bootstrap 95\% intervals for every $\Delta$ are in Figure~\ref{fig:forest}.}
\label{tab:m5}
\footnotesize\setlength{\tabcolsep}{4pt}
\begin{tabular}{lcccccc}
\toprule
Variant & \rhoab{} & sd & $\Delta$\rhoab{} & $\rho_{\mathrm{C}}$ & $\rho_{\mathrm{all}}$ & $\Delta\rho_{\mathrm{all}}$ \\
\midrule
Reference: frozen head, crowd shares & 0.5756 & 0.0023 & --- & 0.4228 & 0.5247 & --- \\
\midrule
Self-distillation, $\lambda=1$, $m=1$ & 0.5809 & 0.0008 & $+0.0053$ & 0.4281 & 0.5300 & $+0.0053$ \\
\quad $\lambda=4$, $m=1$ & 0.5824 & 0.0006 & $+0.0068$ & 0.4318 & 0.5322 & $+0.0075$ \\
\quad $\lambda=4$, $m=3$ & 0.5813 & 0.0001 & $+0.0057$ & 0.4317 & 0.5314 & $+0.0067$ \\
\quad $\boldsymbol{\lambda=8}$, $\boldsymbol{m=1}$ (v1.1) & \textbf{0.5824} & 0.0007 & $\boldsymbol{+0.0069}$ & \textbf{0.4313} & \textbf{0.5321} & $\boldsymbol{+0.0074}$ \\
\quad $\lambda=16$, $m=1$ & 0.5811 & 0.0003 & $+0.0055$ & 0.4296 & 0.5306 & $+0.0059$ \\
\quad cross-fitted teacher, $\lambda=4$ & 0.5799 & 0.0002 & $+0.0043$ & 0.4324 & 0.5307 & $+0.0061$ \\
\quad cross-fitted teacher, $\lambda=8$ & 0.5790 & 0.0006 & $+0.0034$ & 0.4313 & 0.5297 & $+0.0051$ \\
\midrule
Seed ensemble of the reference & 0.5797 & --- & $+0.0042$ & 0.4288 & 0.5294 & $+0.0047$ \\
Seed ensemble of $\lambda=8$ & 0.5831 & --- & $+0.0075$ & 0.4326 & 0.5329 & $+0.0083$ \\
\midrule
Loss: tag weight $\propto r_{SB}$ & 0.5754 & 0.0028 & $-0.0002$ & 0.4239 & 0.5249 & $+0.0003$ \\
Loss: learned per-tag temperature & 0.5753 & 0.0032 & $-0.0003$ & 0.4231 & 0.5246 & $-0.0001$ \\
Loss: per-tag smoothing by $1-r_{SB}$ & 0.5751 & 0.0022 & $-0.0005$ & 0.4243 & 0.5248 & $+0.0002$ \\
\midrule
$\lambda=8$ + per-language feature z-score & 0.5821 & 0.0006 & $+0.0065$ & 0.4317 & 0.5320 & $+0.0073$ \\
$\lambda=8$ + rating-level Bernoulli loss & 0.5816 & 0.0003 & $+0.0061$ & 0.4304 & 0.5312 & $+0.0066$ \\
$\lambda=8$ + rating-level loss + rater embeddings & 0.5812 & 0.0001 & $+0.0056$ & 0.4312 & 0.5312 & $+0.0065$ \\
$\lambda=8$ + aux gender/age heads, $w=0.1$ & 0.5709 & 0.0014 & $-0.0047$ & 0.4173 & 0.5197 & $-0.0050$ \\
$\lambda=8$ + aux gender/age heads, $w=0.3$ & 0.5649 & 0.0012 & $-0.0107$ & 0.4111 & 0.5136 & $-0.0110$ \\
\bottomrule
\end{tabular}
\end{table}

\begin{figure}[t]
\centering
\includegraphics[width=0.9\linewidth]{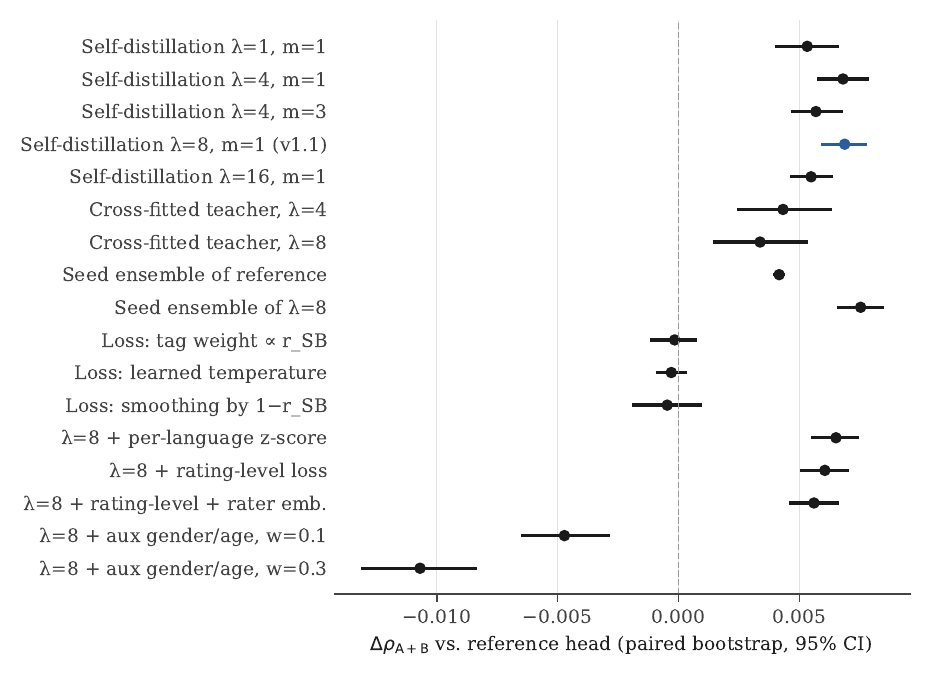}
\caption{Second-round experiments: change in \rhoab{} against the reference head, with 95\% intervals from a paired bootstrap over the 3{,}473 test records (2{,}000 resamples, same resample for every model; seed means). The intervals cover test-set sampling, not seed variance; that of the reference seed ensemble, $[+0.0039,+0.0044]$, is narrower than the marker.}
\label{fig:forest}
\end{figure}

\subsection{Self-distillation: the model as an extra rater}
\label{sec:distill}

The ceiling analysis says that the model's prediction for a recording is a less noisy estimate of the population share than the five-to-ten raters the recording actually has. If so, the prediction should also be a better \emph{training target}, and the natural way to combine the two is Bayesian: treat the teacher's prediction $\hat p_{at}$ as $\lambda$ additional pseudo-ratings and shrink the observed share toward it,
\begin{equation}
p^{*}_{at}=\frac{\mathrm{shown}_{at}\,p_{at}+\lambda\,\hat p_{at}}{\mathrm{shown}_{at}+\lambda},
\qquad c_{at}\propto(\mathrm{shown}_{at}+\lambda)^{1/2},
\end{equation}
so a recording with two ratings is pulled most of the way to the teacher at $\lambda=8$ and a recording with forty ratings hardly at all. The teacher is the mean of the two reference seeds; the student is the same head retrained on $p^{*}$. Because the pseudo-count also gives the 93K training recordings with one or two sessions a usable target, we tried admitting them ($m=1$) against the usual $m=3$.

The result is $+0.0069$ on \rhoab{} (paired bootstrap over test records, 95\% CI $[+0.0059,+0.0078]$ for the seed mean; $[+0.0041,+0.0075]$ and $[+0.0062,+0.0097]$ for the two seeds separately), $+0.0085$ on tier C and $+0.0074$ over all tags at $\lambda=8$, with $\lambda=4$ tied (difference $-0.0001$, CI covering zero) and $\lambda=16$ already lower ($-0.0014$, CI excluding zero); the gain is three times the seed sd of the reference (the student's own sd is smaller, $0.0007$, but distillation is what shrinks it), and it is positive on all 18 tags. Admitting the one-to-two-session recordings adds only $+0.001$: the gain comes from smoothing the targets of recordings the model already trained on, not from more data.

Two controls say what the gain is. First, a \emph{cross-fitted} teacher --- two reference models trained on disjoint author halves, each predicting the other half, so that no training recording's target is produced by a model that saw its labels --- gives \emph{less}, $+0.0034$ at $\lambda=8$ ($-0.0035$ against the in-sample student, CI $[-0.0052,-0.0018]$). Each half-teacher is itself $0.006$--$0.010$ weaker than the full reference, so this control confounds the removal of leakage with a weaker teacher and cannot separate the two; a $k$-fold teacher with $k\geq5$ would, and is the obvious next experiment. What it does show is that in-sample distillation is at least not \emph{worse} than a leak-free one of comparable cost. Second, an ensemble of the two reference seeds gains $+0.0042$ on its own, but after distillation the seed ensemble adds only $+0.0007$, and the student's seed sd falls from $0.0023$ to $0.0007$. Distillation removes most of the seed variance: roughly $0.004$ of the $0.007$ is the same stabilisation an ensemble buys, and the remaining $0.003$ is the shrinkage of noisy shares toward a better estimate (not label smoothing toward the prior, which on its own does nothing: Table~\ref{tab:m5}). A second round with the student as teacher was not run, since the first round fell short of our pre-set $+0.010$ trigger.

\subsection{What does not help}

\textbf{Reliability-aware losses.} Per-tag weights proportional to the tag's split-half reliability, a learned per-tag temperature, and per-tag label smoothing with $\varepsilon_t=(1-r_{SB,t})/2$ all land within $\pm0.0005$ of the reference, with bootstrap intervals that cover zero. The loss already weights every recording by (the root of) its number of ratings; weighting tags on top of that adds nothing.

\textbf{Per-language feature standardisation.} Z-scoring every feature with the statistics of the recording's own language (en, ru, es) --- a label-free fix that has helped cross-corpus emotion recognition --- changes \rhoab{} by $-0.0004$ against the distilled model (CI $[-0.0009,+0.0002]$) and leaves the language gap at 0.131. The gap is not in the feature scale.

\textbf{Rating-level loss and rater embeddings.} We replaced the per-recording binomial loss by a Bernoulli loss over the 3.1M individual ratings, which lets each rater be modelled: the 821 raters with $\geq200$ training ratings (14\% of all ratings) received a learned 16-d embedding concatenated to the head input, every other rater and every evaluation using one shared ``average rater''. The rating-level loss alone is $-0.0008$ against the distilled model (CI $[-0.0016,-0.0000]$; it changes the recording weight from $\sqrt n$ to $n$), and the embeddings a further $-0.0005$ ($-0.0013$ in total, CI $[-0.0021,-0.0005]$). With most raters contributing a handful of sessions, the per-rater signal that helps on small emotion corpora \citep{chou2019everyrating,tavernor2024annotators} is not there to learn.

\textbf{Auxiliary gender and age heads.} Self-reported gender (80\% of training recordings) and age bin (84\%) of the recording's author, used as auxiliary training targets on the head's hidden layer, \emph{hurt}: $-0.0116$ at weight 0.1 and $-0.0176$ at 0.3 against the distilled model they were added to ($-0.0047$ and $-0.0107$ against the undistilled reference), on every tier and both seeds, with the tag NLL on validation worse from the first epoch. The attributes are already linearly present in the frozen features; forcing the hidden layer to encode them displaces what the tags need.

\subsection{Domain shift and continued pretraining}
\label{sec:domain}

The remaining candidate is the encoder's pretraining domain: WavLM-Large was pretrained on English read and broadcast speech, and our recordings are phone-microphone exercises in six languages. Task-adaptive continued pretraining would cost a few GPU-days, so we first measured the shift it would correct. We rebuilt WavLM's masked-prediction task with fixed targets --- a $K=500$ k-means codebook on layer-12 frames of LibriSpeech test-clean \citep{panayotov2015librispeech}, the pretrained mask embedding, the pretraining mask probability and span --- and scored the cross-entropy at masked frames on 2{,}000 utterances of each set (Table~\ref{tab:domain}). Against a uniform guess ($\ln K=6.21$ nats) LibriSpeech retains $1.34$ nats of skill. Our English recordings lose 4\% of that skill and sit at centroid cosine 0.983 to LibriSpeech; Russian and Spanish lose 21\% and sit at 0.91. In representation space (the centroid cosine) the language is the larger shift and the recording channel a small one; on the masked-prediction loss the channel also shows --- Common Voice English, read speech from crowd microphones, loses more skill than our English, and VoxCeleb2, multilingual celebrity interviews from YouTube, loses more than our Russian and Spanish; for VoxCeleb2 language and channel are confounded. Cropping all sets to 6~s changes nothing. The codebook is fitted on 620 LibriSpeech utterances disjoint from the 2{,}000 evaluated. The probe covers WavLM only, since Whisper has no masked-prediction objective to reuse. On this evidence we did not run continued pretraining: our English recordings are nearly in-domain for the encoder, and the non-English quarter of the data already passes through the multilingual Whisper encoder without closing the gap (\S\ref{sec:results}).

\begin{table}[t]
\centering\small
\caption{Masked-prediction probe of WavLM-Large (layer 12, $K=500$ LibriSpeech codebook), 2{,}000 utterances per set. CE at masked frames; skill $=\ln K-\mathrm{CE}$; loss of skill relative to LibriSpeech; accuracy of the masked prediction; cosine between the set's mean layer-12 frame and LibriSpeech's (the LibriSpeech half-vs-half floor is 0.99997). The two public sets are those of \S\ref{sec:external}.}
\label{tab:domain}
\begin{tabular}{lrcccc}
\toprule
Set & mean s & masked CE & skill loss & masked acc. & centroid cos \\
\midrule
LibriSpeech test-clean & 7.2 & 4.880 & --- & 0.276 & 1.000 \\
Ours, English & 15.1 & 4.933 & 4.0\% & 0.245 & 0.983 \\
Common Voice, English & 5.0 & 5.063 & 13.7\% & 0.214 & 0.980 \\
VoxCeleb2 & 7.0 & 5.265 & 28.9\% & 0.174 & 0.976 \\
Ours, Russian + Spanish & 15.2 & 5.165 & 21.4\% & 0.185 & 0.912 \\
\bottomrule
\end{tabular}
\end{table}

\section{External validation on public speech}
\label{sec:external}

Every number so far is measured against our own raters on our own recordings. To test whether the model measures what the tag names say, we scored public corpora that it never saw, through the production service (decode, trim, quality flags, eGeMAPS, the ONNX graph, isotonic calibration; language set to English), with both the undistilled (v1.0) and the distilled (v1.1) head. No corpus has our tags, so each test asks a different question of a different tag. Selections are seeded and keep only an integer speaker index; clips with under 3~s of speech after trimming are rejected by the service and excluded. The model was not adapted to any of these corpora.

\subsection{Does \tg{non\_native} measure accent? Common Voice and EdAcc}

Common Voice English \citep{ardila2020commonvoice} (Scripted Speech 28.0, \texttt{cv-corpus-28.0-2026-12-04}, released by the Mozilla Data Collective on 14 December 2026, CC0) carries a self-reported \tg{accents} field. We kept validated clips of $\geq3$~s with an unambiguous value and formed three groups: \emph{native} (United States, England, Canadian, Australian, New Zealand, Irish, Scottish, Welsh, Northern Irish English), \emph{second-language} (explicit L2 labels: a nationality or first language, ``non-native'', ``with a X accent''), and the \emph{outer circle} \citep{kachru1985circles} --- India and South Asia, Filipino, Hong Kong, Malaysian, Singaporean, West Indies, Nigerian English --- where English is an official or widespread language but not, for most speakers, the first. Composite and vague values were excluded, and we capped the selection at 10 clips per speaker and 300 per accent value: 2{,}439 native, 1{,}229 L2 and 1{,}818 outer-circle clips, plus 300 Southern African English clips, a mixed first- and second-language group that we report but do not use in conclusions (AUC 0.75 against native). The Edinburgh International Accents of English Corpus \citep{sanabria2023edacc} is spontaneous conversation with the speaker's first language standardised by the corpus authors; we took up to 20 segments of $\geq4$~s per speaker (28 native, 74 L2, 18 outer-circle speakers) and report the AUC per speaker on the mean logit, since segments of one person are not independent.

\begin{table}[t]
\centering\small
\caption{\tg{non\_native} on public English, zero-shot. AUC of the raw score between the group and native speakers. Common Voice: per clip ($n$ admitted clips: 1{,}863 native, 1{,}070 L2, 1{,}478 outer circle). EdAcc: per speaker. Speech rate: Spearman between words per second of speech and the \tg{fast} / \tg{slow} scores on all 4{,}650 admitted Common Voice clips, the three groups and Southern African together.}
\label{tab:accent}
\begin{tabular}{llcccc}
\toprule
Corpus & Head & L2 vs native & outer circle vs native & $\rho$(rate, \tg{fast}) & $\rho$(rate, \tg{slow}) \\
\midrule
Common Voice & v1.0 & 0.873 & 0.874 & $+0.484$ & $-0.395$ \\
Common Voice & v1.1 & \textbf{0.886} & \textbf{0.880} & $\boldsymbol{+0.530}$ & $\boldsymbol{-0.444}$ \\
EdAcc (per speaker) & v1.0 & 0.800 & 0.863 & --- & --- \\
EdAcc (per speaker) & v1.1 & \textbf{0.816} & \textbf{0.873} & --- & --- \\
\bottomrule
\end{tabular}
\end{table}

Table~\ref{tab:accent} gives the result. On Common Voice the score separates L2 from native speakers with AUC 0.886 (95\% CI $[0.866,0.905]$, cluster bootstrap by speaker within group, 2{,}000 resamples; the outer-circle AUC below is 0.880 $[0.862,0.897]$), and every native variety has a lower mean score than every L2 or outer-circle value (Canadian lowest, Welsh and Scottish highest among the native; India/South Asia, French and Malaysian highest overall). The rejection rate for short clips differs by group (23.5\% native, 12.9\% L2), but restricting to clips with $\geq5$~s of speech moves the AUC by under $0.003$ in either direction, so the selection does not inflate it. On EdAcc the per-speaker AUC is lower, 0.816, with wide uncertainty (28 native and 74 L2 speakers; bootstrap by speaker gives $[0.70,0.91]$): the speech is spontaneous rather than read, and many of EdAcc's L2 speakers are long-term UK residents. The \tg{fast} and \tg{slow} scores correlate $+0.53$ and $-0.44$ with the measured words per second.

The outer circle is the informative case. The model separates Indian, Singaporean, Filipino or Hong Kong English from the native group about as well as it separates second-language speakers (0.880 vs 0.886 on Common Voice; 0.873 $[0.76,0.97]$ vs 0.816 on EdAcc), although these are, for many of their speakers, first-language varieties. The model was trained on a tag applied by the application's raters, about whom we know only their app language (\S\ref{sec:limitations}), and it reproduces a distinction those raters make; we have not measured the raters' own responses to outer-circle speech (our recordings carry no such annotation), so we state this as a property of the trained tag --- ``does not sound like inner-circle English'' --- and not of the speakers.

\subsection{Is a tag a property of the voice or of the recording? VoxCeleb2}

If a tag names a trait of the speaker, scoring ten different recordings of one person should give ten similar values; if it names something situational, it should not. VoxCeleb2 \citep{chung2018voxceleb2} has many clips per speaker from different YouTube videos. We took 600 speakers from the VoxCeleb Enriched test lists \citep{hechmi2021voxcelebenrich}, which also give gender (405 speakers) and age (272), and 10 clips of $\geq4$~s each: 5{,}946 clips after the service's quality filter. For every tag we computed the one-way intraclass correlation ICC(1) of the raw score across speakers --- the share of score variance that is between speakers --- and the per-clip Spearman correlation with gender and age. Because one speaker's clips come from different videos, ``within speaker'' here includes changes of microphone, room and context, so the ICC is a lower bound for a fixed recording setup.

\begin{table}[t]
\centering\small
\caption{Within-speaker stability on VoxCeleb2 (600 speakers, 5{,}946 clips), v1.1 head. ICC(1): share of score variance between speakers. $r_{SB}$: Spearman--Brown reliability of the tag's labels on \emph{eval\_core} (Appendix~\ref{app:pertag}; with the full-data $r$ of Table~\ref{tab:tags} the correlation below is 0.40). $\rho$ with male ($=1$) and with age per clip over speakers with a known value. Sorted by ICC.}
\label{tab:icc}
\begin{tabular}{llcccc}
\toprule
Tag & Tier & ICC(1) & $r_{SB}$ & $\rho$ male & $\rho$ age \\
\midrule
non\_native & A & 0.820 & 0.78 & $+0.25$ & $-0.10$ \\
deep & A & 0.799 & 0.58 & $+0.73$ & $+0.36$ \\
childish & A & 0.653 & 0.56 & $-0.35$ & $-0.51$ \\
mumbled & B & 0.610 & 0.57 & $+0.37$ & $-0.06$ \\
sexy & B & 0.592 & 0.38 & $-0.34$ & $-0.23$ \\
clear & B & 0.577 & 0.57 & $-0.28$ & $+0.15$ \\
monotone & C & 0.560 & 0.42 & $+0.47$ & $+0.01$ \\
choppy & B & 0.555 & 0.50 & $+0.31$ & $-0.04$ \\
confident & A & 0.529 & 0.60 & $-0.13$ & $+0.09$ \\
expressive & B & 0.524 & 0.58 & $-0.37$ & $+0.10$ \\
nasal & C & 0.519 & 0.29 & $+0.02$ & $-0.12$ \\
authentic & C & 0.476 & 0.39 & $-0.20$ & $+0.25$ \\
weak & B & 0.463 & 0.49 & $+0.24$ & $-0.11$ \\
ai\_generated & C & 0.435 & 0.43 & $-0.09$ & $+0.07$ \\
harsh & C & 0.423 & 0.36 & $+0.00$ & $+0.06$ \\
warm & C & 0.401 & 0.41 & $-0.09$ & $+0.15$ \\
slow & B & 0.399 & 0.54 & $+0.22$ & $+0.18$ \\
fast & A & 0.384 & 0.53 & $+0.03$ & $-0.20$ \\
\bottomrule
\end{tabular}
\end{table}

Table~\ref{tab:icc} orders the tags by stability. The top is the trait tags --- \tg{non\_native} (0.82), \tg{deep} (0.80), \tg{childish} (0.65) --- and the bottom the situational ones, \tg{fast} and \tg{slow} (0.38--0.40): a person's speech rate changes from clip to clip, their pitch does not. The signs against the Enriched metadata are the expected ones: \tg{deep} correlates $+0.73$ with male voices and rises with age, \tg{childish} falls with age ($-0.51$) and is higher for female voices. \tg{monotone} is higher and \tg{expressive} lower for male voices ($+0.47/-0.37$). The same difference is in our raters' labels: on \emph{eval\_core} the mean \tg{monotone} share is 0.206 for male and 0.151 for female authors, and the model's mean probability is 0.207 and 0.148; for \tg{expressive} the shares are 0.151 and 0.196 and the predictions 0.157 and 0.196. The model's gap matches the raters' within 0.006 (0.055 and 0.045 in the labels, 0.059 and 0.039 in the predictions). Male voices have a narrower F0 range in hertz, so we record this as an observation about perception rather than a bias introduced by the model.

\begin{figure}[t]
\centering
\includegraphics[width=0.62\linewidth]{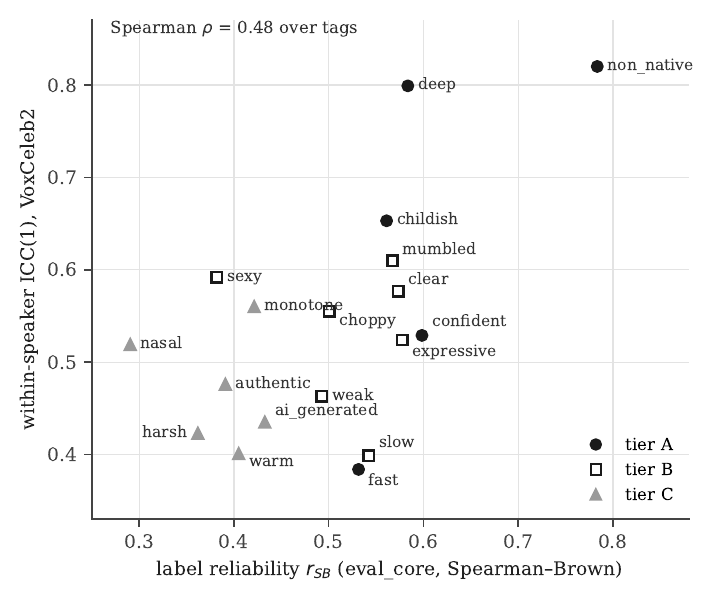}
\caption{Within-speaker stability of each tag's prediction on VoxCeleb2 (v1.1) against the inter-rater reliability of its labels on \emph{eval\_core}. Marker shape is the product tier.}
\label{fig:icc}
\end{figure}

The ICC and the label reliability of a tag are correlated (Figure~\ref{fig:icc}): Spearman $\rho=0.48$ over the 18 tags ($0.59$ without the two situational tags). Resampling speakers, with the 18 reliabilities fixed, gives $[0.38,0.56]$; resampling tags gives $[0.0,0.78]$ --- with 18 points the association is suggestive, not established. The tags whose raters agree least (\tg{nasal} $r_{SB}=0.29$, \tg{harsh} 0.36, \tg{warm} 0.41) are also the ones whose predictions wander most across recordings of one person. We do not claim a causal direction: a property that is hard to hear consistently may be both unreliable to label and variable across recordings of one speaker. Two caveats on \tg{non\_native}: VoxCeleb2 is multilingual and the language input was fixed to English, so part of its 0.82 may be language rather than accent; and, as above, every ICC here is for clips from different videos. Two exceptions are informative: \tg{deep} is far more stable than its labels (0.80 vs 0.58), being close to an objective property of F0 that the model tracks more consistently than raters; \tg{confident} is less stable than its labels (0.53 vs 0.60), being a judgement of delivery that varies with the clip.

\subsection{The distilled head transfers better}
\label{sec:transfer}

On every accent and speech-rate metric the distilled head v1.1 is above the undistilled v1.0: $+0.0135$ (95\% CI $[+0.009,+0.019]$, cluster bootstrap by speaker) and $+0.0056$ ($[+0.002,+0.009]$) AUC on Common Voice, $+0.016$ and $+0.010$ on EdAcc (intervals covering zero), $+0.05$ in both speech-rate correlations. Its within-speaker ICC is significantly higher on 9 of 18 tags (largest on \tg{choppy} $+0.052$, \tg{deep} $+0.033$, \tg{monotone}, \tg{slow} and \tg{expressive} $+0.02$--$0.03$), significantly lower on two (\tg{weak} $-0.033$, \tg{confident} $-0.010$), and unchanged on seven. The direction is consistent across the accent comparisons on two corpora, the speech-rate comparison, and most tags on the third. A gain obtained by fitting the model to its own predictions on our data could in principle have been a fit to our raters' idiosyncrasies; the public corpora, with their own speakers, microphones and ground truth, give no sign of that. This, more than the in-domain $+0.007$, is why v1.1 is the deployed model.

\section{Deployment}

The production model is exported as one ONNX graph (fp16 compute with fp32 islands around the convolutional front-ends, LayerNorm and the top two WavLM layers, which do not pass a parity test in pure fp16). Parity against the PyTorch model is $|\Delta p|\leq1.2\times10^{-5}$ in fp32 and $7.3\times10^{-4}$ in fp16 on CUDA for v1.0, and $7.2\times10^{-5}$ and $2.5\times10^{-3}$ for v1.1; the two bundles share the encoders and differ only in the head weights and calibration, so a model update is a 20~MB file swap. The adoption rule for v1.1 was: significant on both seeds against the pooled seed sd ($3.4$ and $4.7$~sd), no regression of ECE (0.012 $\to$ 0.011) or of the language gap (within the reference seed spread), and confirmed on external data (\S\ref{sec:external}). The service runs on one NVIDIA A10G (\texttt{g5.2xlarge}) behind an HTTP API, at a median latency of about 1.0~s and p95 of 1.03~s per 20-s recording at 2 requests/s. The GPU time per recording is 230~ms; the remainder is CPU-side eGeMAPS extraction (450~ms, single-threaded in openSMILE) and Whisper log-mel computation, which run in a process pool in parallel with the GPU. One instance sustains 4.1 requests/s, about three times our production load at its worst minute and more than an order of magnitude above the average, so a single instance with a standby suffices. Batching windows on the GPU yields only 5--14\% more throughput, because the Whisper encoder pads every input to 30~s. The marginal cost is about \$0.0001 per recording at full load. On 15 held-out recordings under 30~s scored through the service, every prediction matched the offline model within $|\Delta p|\leq0.005$.

\section{Limitations}
\label{sec:limitations}

\textbf{Raters are not a representative population.} They are users of a voice-training application, self-selected; the ``population share'' the model estimates is theirs. The only thing we know about a rater is the language of the recordings they rate, and most rate English; we have no demographic information on raters and make no claim about where they are from. Tag semantics may differ across cultures.

\textbf{\tg{non\_native} is not ``native''.} Within Russian and Spanish the model barely exceeds chance, and within English it classifies outer-circle varieties --- Indian, Singaporean, Filipino, Hong Kong English --- as non-native with the same confidence as second-language speech (\S\ref{sec:external}). The second reproduces a distinction the raters' labels contain, whatever its origin; a product that shows the tag should say ``inner-circle accent'' rather than ``native''. More non-English data and raters are the only fix we see for the first; per-language target centering and per-language feature standardisation did not help.

\textbf{The language gap is only partly understood.} The 0.13 gap between English and Russian or Spanish did not move in any of eleven experiments. About 40\% of it is label reliability (\S\ref{sec:results}); the rest is model, concentrated in \tg{non\_native}. The masked-prediction probe shows WavLM is further from Russian and Spanish than from English, but the multilingual Whisper encoder is already in the model and does not close the gap, so the encoder is not the whole story. More non-English raters per recording would raise both the ceiling and the training signal.

\textbf{Uneven history.} Nine of the 18 tags have one year of data against two to four for the rest; \tg{authentic} has the fewest and the lowest reliability ($r=0.32$). These will improve with time, not with modelling.

\textbf{External tests cover a few tags.} Public corpora supply ground truth for accent, speech rate, gender and age, and a stability test for every tag, but none for \tg{confident}, \tg{warm} or \tg{harsh} themselves; fluency corpora with distributed audio were not available to us. The VoxCeleb2 stability numbers are lower bounds, since one speaker's clips come from different videos.

\textbf{Four early ablations are single-seed and WavLM-only.} The handcrafted, auxiliary-tag and rater-weight switches were measured on an earlier grid before the Whisper branch was added. Their effects are small enough that we do not expect the conclusion to change; every second-round experiment (\S\ref{sec:limits}) is two-seed on one feature cache.

\textbf{Rater weights touch the evaluation targets.} Rater quality (\S\ref{sec:filter}) is estimated on recordings with at least eight other sessions, which includes \emph{eval\_core}, and the evaluation shares are rater-weighted. Against unweighted shares every $\rho$ is about $0.006$ lower and every difference between models is unchanged (\S\ref{sec:results}), so the weights do not drive the comparisons. A time-split test set of recordings rated after the export date would also remove the use of \emph{eval\_core} for the choice of $\lambda$ and every other decision in \S\ref{sec:limits}; it is not in this version.

\textbf{Uncertainty.} For one tag at $\rho\approx0.58$ and $n=3{,}473$ the 95\% interval of $\rho$ itself is about $\pm0.02$; the paired comparisons between variants are much tighter because they share records, and we give paired bootstrap intervals for all of them (Figure~\ref{fig:forest}). They cover test-set sampling, not seed variance, for which we have two seeds. The EdAcc per-speaker AUCs and the ICC--reliability correlation rest on 28--74 speakers and 18 tags respectively, and their intervals are given where they appear.

\textbf{No release.} The dataset contains users' voice recordings and cannot be shared; the code is tied to it. We report every number needed to assess the method, and the external tests of \S\ref{sec:external} are on public corpora with seeded selections; the EdAcc segment list with per-segment scores, group aggregates for all three corpora, and, for Common Voice and VoxCeleb2, the selection procedure and script rather than clip lists, are included as ancillary files of this arXiv submission, so that a comparable model can be scored the same way. A public benchmark of crowd-rated perceptual tags on open audio is in preparation.

\section{Ethical considerations}

The ratings and recordings were produced by users of the application under its terms of service, which cover the use of recordings and ratings for improving the service; raters rate anonymously and recordings carry no identity in the training data, which is keyed by hashed identifiers. The model estimates how a particular population of listeners perceives a voice. Three of its outputs call for care. \tg{non\_native} marks speech that does not sound like inner-circle English, and can disadvantage speakers of outer-circle and second-language Englishes if used for anything but self-directed practice; we show it only for English recordings, only to the speaker, and never as a filter or ranking. \tg{sexy} and \tg{childish} are perceptions that the raters volunteered; they are shown to the speaker as such and not used in any downstream decision. The scoring service is stateless: it reads a recording from the application's storage, returns the scores and keeps no copy. The recordings themselves are retained by the application under its terms of service; they are not sold, shared or released to third parties, which is also why the dataset is not published. The model should not be used to screen, rank or evaluate people, and we do not license it for that.

\section{Conclusion}

A head on frozen pretrained speech features predicts how listeners perceive a voice at 0.85 of the ceiling set by the labels; trained on half the raters, it predicts the other half as well as about seventeen raters would, against the five a half-sample has. Fine-tuning the WavLM encoder, more expressive pooling, a second encoder, reliability-aware losses, per-rater modelling and auxiliary speaker attributes each contribute at most a few thousandths of Spearman correlation or hurt; the one thing that helps is to let the model act as an additional rater of its own training data, which is also what the ceiling analysis predicts. The predictions carry over to public speech: the model separates accents it was never labelled with, tracks measured speech rate, and gives a person a voice profile that is stable across recordings for the trait tags, with a stability that tends to follow how consistently the raters label the tag. For crowd-labelled perceptual attributes at this scale, the labels, not the acoustic model, set what can be measured, and the useful work is on them: more raters per recording, better-balanced languages, consistent tag sets, and an explicit account of whose perception the labels encode.

\bibliographystyle{plainnat}
\bibliography{refs}

\appendix
\section{Per-tag results}
\label{app:pertag}

\begin{table}[H]
\centering\small
\caption{Per-tag results on \emph{eval\_core} for the undistilled head v1.0, on all records where the tag was shown ($n$). Reliability and ceiling ratios are in Table~\ref{tab:matched}.}
\label{tab:pertag}
\begin{tabular}{llrcccc}
\toprule
Tag & Tier & $n$ & $\rho$ & AUC@0.3 & NLL ratio & ECE \\
\midrule
confident & A & 3473 & 0.711 & 0.865 & 0.888 & 0.017 \\
deep & A & 3473 & 0.650 & 0.933 & 0.828 & 0.023 \\
childish & A & 3473 & 0.523 & 0.976 & 0.730 & 0.008 \\
fast & A & 2199 & 0.430 & 0.897 & 0.841 & 0.004 \\
non\_native & A & 2199 & 0.662 & 0.920 & 0.771 & 0.013 \\
\midrule
sexy & B & 3473 & 0.466 & 0.883 & 0.871 & 0.008 \\
weak & B & 3473 & 0.625 & 0.889 & 0.881 & 0.012 \\
expressive & B & 2199 & 0.590 & 0.820 & 0.905 & 0.013 \\
slow & B & 2199 & 0.576 & 0.885 & 0.880 & 0.014 \\
choppy & B & 2199 & 0.510 & 0.827 & 0.894 & 0.011 \\
clear & B & 2199 & 0.630 & 0.843 & 0.915 & 0.013 \\
mumbled & B & 2199 & 0.508 & 0.870 & 0.841 & 0.011 \\
\midrule
monotone & C & 3473 & 0.594 & 0.822 & 0.934 & 0.005 \\
nasal & C & 3473 & 0.375 & 0.851 & 0.945 & 0.013 \\
harsh & C & 3473 & 0.358 & 0.885 & 0.926 & 0.012 \\
warm & C & 3185 & 0.474 & 0.758 & 0.949 & 0.008 \\
ai\_generated & C & 2237 & 0.319 & 0.805 & 0.933 & 0.001 \\
authentic & C & 2070 & 0.427 & 0.723 & 0.959 & 0.008 \\
\bottomrule
\end{tabular}
\end{table}

\begin{table}[H]
\centering\small
\caption{Per-tag ceiling on matched record sets: \emph{eval\_core} records on which the tag was shown in both rater halves ($n$). $r$: split-half Spearman between the halves; $C=\sqrt{2r/(1+r)}$; $\rho$ of each head against the full-panel share on the same records. The later tags lose 14--20\% of their records relative to Table~\ref{tab:pertag} and their $\rho$ rises, because records shown in both halves have more sessions.}
\label{tab:matched}
\begin{tabular}{llrcccccc}
\toprule
Tag & Tier & $n$ & $r$ & $C$ & $\rho$ v1.0 & $\rho/C$ v1.0 & $\rho$ v1.1 & $\rho/C$ v1.1 \\
\midrule
confident & A & 3465 & 0.427 & 0.774 & 0.710 & 0.918 & 0.715 & 0.924 \\
deep & A & 3465 & 0.412 & 0.764 & 0.650 & 0.850 & 0.655 & 0.857 \\
childish & A & 3465 & 0.390 & 0.749 & 0.523 & 0.699 & 0.527 & 0.704 \\
fast & A & 1841 & 0.362 & 0.729 & 0.510 & 0.700 & 0.517 & 0.710 \\
non\_native & A & 1841 & 0.644 & 0.885 & 0.777 & 0.877 & 0.789 & 0.891 \\
\midrule
sexy & B & 3465 & 0.236 & 0.618 & 0.466 & 0.754 & 0.474 & 0.767 \\
weak & B & 3465 & 0.327 & 0.702 & 0.625 & 0.890 & 0.627 & 0.894 \\
expressive & B & 1841 & 0.406 & 0.760 & 0.663 & 0.873 & 0.675 & 0.888 \\
slow & B & 1841 & 0.372 & 0.736 & 0.632 & 0.859 & 0.648 & 0.881 \\
choppy & B & 1841 & 0.334 & 0.707 & 0.615 & 0.870 & 0.638 & 0.902 \\
clear & B & 1841 & 0.402 & 0.757 & 0.690 & 0.911 & 0.703 & 0.929 \\
mumbled & B & 1841 & 0.396 & 0.753 & 0.627 & 0.832 & 0.639 & 0.848 \\
\midrule
monotone & C & 3465 & 0.267 & 0.649 & 0.594 & 0.915 & 0.594 & 0.915 \\
nasal & C & 3465 & 0.170 & 0.539 & 0.374 & 0.695 & 0.377 & 0.701 \\
harsh & C & 3465 & 0.221 & 0.602 & 0.358 & 0.594 & 0.360 & 0.599 \\
warm & C & 2562 & 0.254 & 0.637 & 0.512 & 0.803 & 0.522 & 0.819 \\
ai\_generated & C & 1927 & 0.276 & 0.657 & 0.339 & 0.516 & 0.354 & 0.539 \\
authentic & C & 1667 & 0.243 & 0.625 & 0.488 & 0.782 & 0.509 & 0.814 \\
\midrule
A & & & 0.447 & 0.780 & 0.634 & 0.809 & 0.640 & 0.817 \\
B & & & 0.353 & 0.719 & 0.617 & 0.855 & 0.629 & 0.873 \\
A+B & & & 0.392 & 0.745 & 0.624 & 0.836 & 0.634 & 0.849 \\
C & & & 0.238 & 0.618 & 0.444 & 0.718 & 0.453 & 0.731 \\
all 18 & & & 0.341 & 0.702 & 0.564 & 0.797 & 0.574 & 0.810 \\
\bottomrule
\end{tabular}
\end{table}

\begin{table}[H]
\centering\small
\caption{Per-tag Spearman $\rho$ on \emph{eval\_core}: undistilled head v1.0 against baselines, and the effect of the Whisper branch (two-seed means).}
\begin{tabular}{llcccccc}
\toprule
Tag & Tier & Ours & WavLM-B+ & eGeMAPS & WavLM-L only & + Whisper & $\Delta$ \\
\midrule
confident & A & 0.711 & 0.660 & 0.485 & 0.703 & 0.709 & $+0.007$ \\
deep & A & 0.650 & 0.572 & 0.564 & 0.644 & 0.650 & $+0.006$ \\
childish & A & 0.523 & 0.465 & 0.449 & 0.518 & 0.523 & $+0.006$ \\
fast & A & 0.430 & 0.374 & 0.265 & 0.415 & 0.429 & $+0.013$ \\
non\_native & A & 0.662 & 0.608 & 0.471 & 0.660 & 0.668 & $+0.007$ \\
sexy & B & 0.466 & 0.367 & 0.282 & 0.462 & 0.465 & $+0.004$ \\
weak & B & 0.625 & 0.556 & 0.445 & 0.613 & 0.621 & $+0.008$ \\
expressive & B & 0.590 & 0.491 & 0.362 & 0.586 & 0.591 & $+0.005$ \\
slow & B & 0.576 & 0.484 & 0.409 & 0.570 & 0.582 & $+0.012$ \\
choppy & B & 0.510 & 0.441 & 0.341 & 0.518 & 0.521 & $+0.003$ \\
clear & B & 0.630 & 0.530 & 0.374 & 0.626 & 0.633 & $+0.006$ \\
mumbled & B & 0.508 & 0.403 & 0.288 & 0.500 & 0.512 & $+0.012$ \\
monotone & C & 0.594 & 0.499 & 0.425 & 0.574 & 0.589 & $+0.015$ \\
nasal & C & 0.375 & 0.245 & 0.205 & 0.361 & 0.372 & $+0.011$ \\
harsh & C & 0.358 & 0.282 & 0.275 & 0.347 & 0.358 & $+0.011$ \\
warm & C & 0.474 & 0.388 & 0.289 & 0.451 & 0.471 & $+0.020$ \\
ai\_generated & C & 0.319 & 0.212 & 0.184 & 0.310 & 0.320 & $+0.010$ \\
authentic & C & 0.427 & 0.284 & 0.301 & 0.413 & 0.432 & $+0.019$ \\
\bottomrule
\end{tabular}
\end{table}

\section{Rater-split ceiling per tag}

\begin{table}[H]
\centering\small
\caption{Per-tag rater-split analysis (\S\ref{sec:ceiling}), \emph{eval\_core}, two-seed means, on the matched records of Table~\ref{tab:matched}. $k$: number of raters whose pooled share would match $\rho_{\mathrm{model}}$ under Spearman--Brown (footnote in \S\ref{sec:ceiling}); means 14.3 (A), 19.8 (B), 17.5 (A+B), 16.3 (C).}
\label{tab:ceilingtags}
\begin{tabular}{llrcccccc}
\toprule
Tag & Tier & $n$ & $\rho_{\mathrm{human}}$ & $\rho_{\mathrm{model}}$ & ratio & ceiling & model/ceiling & $k$ \\
\midrule
confident & A & 3465 & 0.427 & 0.586 & 1.37 & 0.654 & 0.90 & 27.6 \\
non\_native & A & 1841 & 0.644 & 0.716 & 1.11 & 0.803 & 0.89 & 10.8 \\
deep & A & 3465 & 0.412 & 0.538 & 1.31 & 0.642 & 0.84 & 16.9 \\
childish & A & 3465 & 0.390 & 0.453 & 1.16 & 0.625 & 0.73 & 8.7 \\
fast & A & 1841 & 0.362 & 0.411 & 1.14 & 0.602 & 0.68 & 7.7 \\
clear & B & 1841 & 0.402 & 0.556 & 1.38 & 0.634 & 0.88 & 24.8 \\
expressive & B & 1841 & 0.406 & 0.541 & 1.33 & 0.637 & 0.85 & 18.9 \\
weak & B & 3465 & 0.327 & 0.484 & 1.48 & 0.572 & 0.85 & 26.0 \\
choppy & B & 1841 & 0.334 & 0.478 & 1.43 & 0.578 & 0.83 & 21.6 \\
slow & B & 1841 & 0.372 & 0.492 & 1.33 & 0.610 & 0.81 & 15.7 \\
mumbled & B & 1841 & 0.396 & 0.490 & 1.24 & 0.629 & 0.78 & 11.7 \\
sexy & B & 3465 & 0.236 & 0.362 & 1.53 & 0.486 & 0.75 & 20.2 \\
monotone & C & 3465 & 0.267 & 0.433 & 1.62 & 0.517 & 0.84 & 32.4 \\
warm & C & 2562 & 0.254 & 0.382 & 1.50 & 0.504 & 0.76 & 19.8 \\
authentic & C & 1667 & 0.243 & 0.338 & 1.39 & 0.492 & 0.69 & 13.8 \\
nasal & C & 3465 & 0.170 & 0.276 & 1.63 & 0.412 & 0.67 & 19.8 \\
harsh & C & 3465 & 0.221 & 0.263 & 1.19 & 0.470 & 0.56 & 8.0 \\
ai\_generated & C & 1927 & 0.276 & 0.245 & 0.89 & 0.525 & 0.47 & 3.6 \\
\bottomrule
\end{tabular}
\end{table}

\end{document}